\documentclass[%
reprint,
superscriptaddress,
amsmath,amssymb,
aps,
floatfix,
ekeyshown,
twocolumn
]{revtex4}

\usepackage{color}
\usepackage{comment}
\usepackage{graphicx}
\usepackage{dcolumn}
\usepackage{bm}
\usepackage{multirow}

\usepackage{amsmath,amssymb,amsfonts,bm}
\usepackage{graphicx}
\usepackage{booktabs}
\usepackage{dcolumn}
\usepackage{hyperref}
\usepackage{xcolor}
\usepackage{tikz}
\usetikzlibrary{arrows.meta,positioning,shapes.geometric,fit,calc,backgrounds}

\hypersetup{
    colorlinks=true,
    linkcolor=blue!70!black,
    citecolor=blue!70!black,
    urlcolor=blue!70!black
}

\newcommand{\dd}{\mathrm{d}}
\newcommand{\ii}{i}
\newcommand{\ee}{e}
\newcommand{\tr}{\operatorname{tr}}
\newcommand{\Ord}{\mathcal{O}}
\newcommand{\telli}{\tilde{\ell}}
\newcommand{\nbar}{\bar{n}}
\newcommand{\Qbar}{\bar{Q}}
\newcommand{\abar}{\bar{a}}

\newcommand{\bF}{{\bf F}}
\newcommand{\bI}{{\bf 1}}
\newcommand{\bU}{{\bf U}}

\begin{document}

\title{Higher-order spectrum of fermionic quasi-bound states around a Kerr-Newman black hole}

\author{Cheng-Bo Yang}
\affiliation{CAS Key Laboratory of Theoretical Physics, Institute of Theoretical Physics, 
Chinese Academy of Sciences, Beijing 100190, China}
\affiliation{School of Physical Sciences, University of Chinese Academy of Sciences, No. 19A Yuquan Road, Beijing 100049, China}

\author{Guang-Shang Chen}
\affiliation{Key Laboratory of Particle Physics and Particle Irradiation (MOE), Institute of Frontier and Interdisciplinary Science, Shandong University, Qingdao, 266237, Shandong, China}

\author{Shou-Shan Bao}
\email[]{ssbao@sdu.edu.cn}
\affiliation{Key Laboratory of Particle Physics and Particle Irradiation (MOE), Institute of Frontier and Interdisciplinary Science, Shandong University, Qingdao, 266237, Shandong, China}

\author{Yue-Liang Wu}
\email[]{ylwu@itp.ac.cn}
\affiliation{CAS Key Laboratory of Theoretical Physics, Institute of Theoretical Physics, 
Chinese Academy of Sciences, Beijing 100190, China}
\affiliation{International Centre for Theoretical Physics Asia-Pacific (ICTP-AP), UCAS, Beijing 100190, China}
\affiliation{Taiji Laboratory for Gravitational Wave Universe (Beijing/Hangzhou), University of Chinese Academy of Sciences (UCAS), Beijing 100049, China}
\affiliation{School of Fundamental Physics and Mathematical Sciences, Hangzhou Institute for Advanced Study, UCAS, Hangzhou 310024, China}

\author{Hong Zhang}
\email[]{hong.zhang@sdu.edu.cn}
\affiliation{Key Laboratory of Particle Physics and Particle Irradiation (MOE), Institute of Frontier and Interdisciplinary Science, Shandong University, Qingdao, 266237, Shandong, China}

\date{\today}

\begin{abstract}
The quasi-bound spectrum of Dirac fields around black holes encodes the spin–orbit and spin–spin couplings between the fermion and the background geometry, making it a sensitive probe of gravitational–spin interactions and a promising precision test of gravitational theories in the strong-field regime.
We develop a general perturbative matrix-matching framework for the
quasi-bound states of a massive, electrically charged Dirac field in
Kerr--Newman spacetime.
Working directly with the coupled first-order radial equations, we introduce a Laurent-series
transformation that eliminates subleading inverse powers of the radial coordinate.
The scheme can be extended to higher orders.
At next-to-leading order, we obtain the complete $\mathcal{O}(\epsilon^4)$ fine structure and
compare our result with earlier perturbative predictions based on hydrogenic boundary conditions.
At next-to-next-to-leading order, we obtain the $\mathcal{O}(\epsilon^5)$ hyperfine correction,
which lifts the degeneracy of the $1s_{1/2}$ ground state, in contrast to earlier analytic
predictions and in agreement with high-precision numerical results.

\end{abstract}

\maketitle

\section{Introduction}\label{sec:intro}

The detection of gravitational waves from compact binary coalescences
\cite{LIGOScientific:2016aoc, LIGOScientific:2026bhc} and the imaging of the shadows of
M87$^\ast$ and Sgr~A$^\ast$ \cite{EventHorizonTelescope:2019dse,EventHorizonTelescope:2022wkp}
have opened a precision era in the study of strong gravitational fields. 
The possibility that black holes can trap massive fields has also stimulated interest in
\textit{gravitational atoms}, the gravitational analogues of the hydrogen atom.
The trapped modes are known as quasi-bound states (QBSs) because they have finite lifetimes.
Particle annihilations or transitions between levels may generate continuous gravitational waves
\cite{Zeldovich:1971ffh, Press:1972zz, Detweiler:1980uk, Dolan:2007mj, Brito:2015oca, Baumann:2019eav, Guo:2022mpr}. 

For bosons, the cloud can grow through superradiant instability.
For fermions, the situation is different.
Classical Dirac fields do not exhibit superradiant amplification.
In the quantum theory, the Pauli exclusion principle also limits the occupation of each fermionic
state \cite{Bekenstein:1977mv, Iyer:1978du, Kim:1997hy, Dai:2023zcj}.
Nevertheless, massive Dirac fields around a black hole still admit long-lived QBSs, which are
trapped by the competition between gravitational attraction and the centrifugal barrier.
In the weak-coupling regime, their complex frequencies $\omega = \omega_R + i\,\omega_I$ satisfy
$|\omega_I| \ll \omega_R$
\cite{Dolan:2015eua,Huang:2017nho,Konoplya:2017tvu}. 
The spectrum encodes the relativistic fine structure, the lifting of parity degeneracy, and the
hyperfine structure induced by the underlying geometry.
A precise analytic description of this spectrum provides a way to probe spin--gravity
interactions in strong gravitational fields.

The study of Dirac QBSs around black holes has a long history.
The seminal works on the separation of the Dirac equation
\cite{Brill:1957fx,Chandrasekhar:1976ap,Page:1976jj} and the subsequent analyses of the spectrum
\cite{Unruh:1976fm, Ternov:1980st, Ternov:1988xy, Sporea:2019iwk} established the leading-order
hydrogen-like level structure
\begin{equation}
    \omega_R \simeq \mu\left(1 - \frac{(\mu M + qQ)^2}{2\bar n^2}\right)    
\end{equation}
together with a decay rate that is suppressed by a power of the coupling
\begin{equation}
    \omega_I \sim -\mu(\mu M)^{2\ell}(\mu M+qQ)^{2\ell+2+s}.
\end{equation} 
These predictions agree with numerical studies
\cite{Lasenby:2002mc, Dolan:2015eua, Huang:2017nho, Konoplya:2017tvu}, which also revealed richer
spectral structure beyond the weak-coupling approximation.
In particular, several numerical studies have confirmed the splitting due to frame dragging in
rotating backgrounds but have also revealed discrepancies with earlier analytic predictions
\cite{Ternov:1988xy, Dolan:2015eua, Konoplya:2017tvu}.

A systematic analytic framework that quantitatively reproduces the complex QBS spectrum beyond
leading order is still lacking.
Although perturbative treatments based on hydrogenic boundary conditions have improved our
understanding of the fine structure \cite{Dolan:2015eua}, higher-order corrections to the
lifetimes remain incompletely understood.
Recent work has improved the lifetime estimate by incorporating higher-order corrections to the
effective angular momentum \cite{Chen:2025enc, Chen:2026twf}.
Unlike conventional matching schemes \cite{Detweiler:1980uk, Ternov:1980st}, the matrix-matching
method retains the coupled structure of the two helicity components, allowing systematic
improvements to both the real and imaginary parts of the spectrum.

In this work, we extend the perturbative \emph{matrix-matching} framework to higher orders.
Working directly with the first-order system, we use a Laurent-series transformation to absorb
higher inverse powers of the radial coordinate order by order without altering the previously
determined lower-order solution.
Applying this method to the Kerr--Newman background, we obtain the complete
$\mathcal{O}(\epsilon^4)$ fine structure and recover the Schwarzschild and Reissner--Nordstr\"om
limits.
At next-to-next-to-leading order, we resolve the splitting due to frame dragging and find
agreement with the weak-coupling numerical results \cite{Dolan:2015eua}.
We also derive a universal expression for higher-order corrections to the lifetimes, bringing the
analytic predictions into closer agreement with numerical results.



Section~\ref{sec:setup} introduces the Dirac equation in Kerr--Newman (KN) spacetime, gives the
separated angular and radial equations, and defines the weak-coupling expansion.
Section~\ref{sec:method} presents the general matrix-matching scheme and derives the master
spectral equation.
Section~\ref{sec:result} applies the scheme to obtain the leading-order spectrum, the
next-to-leading-order fine structure, and the next-to-next-to-leading-order hyperfine structure.
It also compares these results with high-precision numerical calculations.
Section~\ref{sec:conclusion} summarizes our findings and discusses possible extensions. 
Throughout this paper, we adopt units $\hbar=c=G_N=1$.

\section{Charged fermion around a Kerr-Newman black hole}\label{sec:setup}

In Boyer-Lindquist coordinates $(t, r, \theta, \varphi)$, the spacetime outside a Kerr-Newman black hole of mass $M$, spin parameter $a$, and electric charge $Q$ is described by the line element
\begin{equation}
    \begin{aligned}
        \dd s^2 = -\frac{\Delta}{\Sigma}\left(\dd t - a\sin^2\theta\,\dd\varphi\right)^2 + \frac{\Sigma}{\Delta}\dd r^2 + \Sigma\,\dd\theta^2 & \\
        + \frac{\sin^2\theta}{\Sigma}\left[(r^2 + a^2)\dd\varphi - a\,\dd t\right]^2,
    \end{aligned}
\end{equation}
where the metric functions are
\begin{equation}
\begin{aligned}
    \Delta &= r^2 - 2Mr + a^2 + Q^2, \\
    \Sigma &= r^2 + a^2\cos^2\theta.
\end{aligned}
\end{equation}
We restrict attention to the subextremal case $M^2 > a^2+Q^2$.
The black hole then has two distinct horizons at
\begin{equation}
    r_\pm = M \pm \sqrt{M^2 - a^2 - Q^2}.
\end{equation}
The accompanying electromagnetic four-potential is
\begin{equation}\label{eq:Amu}
A = -\frac{Qr}{\Sigma}\left(\dd t - a\sin^2\theta\,\dd\varphi\right).
\end{equation}

We consider a Dirac spinor field $\Psi$ of mass $\mu$ and electric charge $q$ minimally coupled
to gravity and the electromagnetic field.
Following Chandrasekhar and Page~\cite{Chandrasekhar:1976ap,Page:1976jj}, we describe the field
using the four-component Dirac equation.
Consider a separated mode of the form 
\begin{equation}
    \Psi = e^{-i(\omega t - m\varphi)}R_\pm(r)S_\pm(\theta)
\end{equation}
Here, $\omega$ is the frequency and $m \in \mathbb{Z} + \frac{1}{2}$ is a half-integer azimuthal
quantum number.
We expand the angular functions in a spherical basis labeled by a positive integer $\ell$ and a
parity label $s=\pm$~\cite{Dolan:2009kj}.
The expansion coefficients satisfy a three-term recurrence, which yields the following
weak-coupling expansion of the separation constant
\begin{equation}\label{eq:lam_exp}
\lambda = s\ell + \lambda^{(1)} + \lambda^{(2)} + \lambda^{(3)} + \dots.
\end{equation}
The superscripts denote the perturbative orders.
The first three corrections are given in Appendix~\ref{app:angular-eigen}.
In the weak-coupling regime, the angular sector of a mode can be labeled by $(\ell, s, m)$.
The spectroscopic notation $(j, l, m)$ is also used in the literature
\cite{Dolan:2009kj, Dolan:2015eua, Huang:2017nho}.
The spherical eigenvalue $\ell$ is related to the total and orbital angular momentum quantum
numbers $j$ and $l$ by
\begin{equation}
    \begin{aligned}
        \ell &= j-\frac12, &
        j &= l - \frac{s}{2}.
    \end{aligned}
\end{equation}
Table~\ref{tab:rn_comparison} lists the corresponding quantum numbers for the first few states.

In the radial sector, the coupled equations read
\begin{subequations}\label{eq:rad_r}
\begin{align}
\sqrt{\Delta}\left(\partial_r - \frac{\ii\Omega(r)}{\Delta}\right)R_1 &= (\lambda + \ii\mu r)R_2, \\
\sqrt{\Delta}\left(\partial_r + \frac{\ii\Omega(r)}{\Delta}\right)R_2 &= (\lambda - \ii\mu r)R_1,
\end{align}
\end{subequations}
with the radial frequency-charge function
\begin{equation}\label{eq:Om_r}
\Omega(r) = \omega(r^2 + a^2) - am + qQr.
\end{equation}
In this sign convention, $qQ > 0$ corresponds to an attractive electrostatic interaction supplementing gravity, whereas $qQ < 0$ is repulsive.

To isolate the horizon and far-field scales cleanly, we introduce the dimensionless shifted radial coordinate
\begin{align}
    x=\frac{r-M}{M},
\end{align}
and the horizon parameter
\begin{equation}\label{eq:x_b_def}
b \equiv \frac{r_+ - r_-}{r_+ + r_-} = \sqrt{1 - \abar^2 - \Qbar^2},
\end{equation}
with $\abar \equiv a/M$ and $\Qbar=Q/M$.
The outer horizon lies at $x = b$, and Eq.~\eqref{eq:rad_r} takes the dimensionless form
\begin{subequations}\label{eq:rad_x}
\begin{align}
\left(\partial_x - \frac{\ii\Omega(x)}{x^2 - b^2}\right)R_1 &= \frac{\lambda + \ii\mu M(1+x)}{\sqrt{x^2 - b^2}}R_2, \\
\left(\partial_x + \frac{\ii\Omega(x)}{x^2 - b^2}\right)R_2 &= \frac{\lambda - \ii\mu M(1+x)}{\sqrt{x^2 - b^2}}R_1.
\end{align}
\end{subequations}
Correspondingly, 
\begin{equation}\label{eq:Om_x}
\Omega(x) = \omega M(1+x)^2 + qQ(1+x) + \frac{a}{M}(\omega a - m).
\end{equation}
Combining the two radial components into the column vector $R(x) = (R_1(x), R_2(x))^T$, we
rewrite Eq.~\eqref{eq:rad_x} as
\begin{equation}\label{eq:rad_mat}
\left(\partial_x - \frac{\ii\Omega(x)}{x^2 - b^2}\sigma_3 - \frac{\lambda\sigma_1 - \mu M(1+x)\sigma_2}{\sqrt{x^2 - b^2}}\right)R = 0,
\end{equation}
with $\sigma_1, \sigma_2, \sigma_3$ the Pauli matrices.

\section{General Matrix-Matching Scheme}\label{sec:method}

In our earlier studies of Schwarzschild and Reissner--Nordstr\"om (RN) black holes
\cite{Chen:2025enc, Chen:2026twf}, we introduced a direct matrix-matching method to solve the
coupled radial equations and determine the QBS spectrum in the weak-coupling regime
\begin{equation}\label{eq:power_counting}
    \omega M < \mu M \sim qQ \sim \Ord(\epsilon).
\end{equation}
We approximate the coupled system directly using Whittaker functions in the far region and
hypergeometric functions in the near-horizon region.
This approach avoids eliminating one spinor component to obtain a second-order Klein--Gordon-like
equation.
We determine the spectrum by matching the ratios of the two branch coefficients in the overlap
region.
Here we extend this method to higher perturbative orders and to subextremal Kerr--Newman black
holes.

\subsection{Laurent-series transformation and the Whittaker solution in the far region}

In the far-field region $x \gg b$, expanding the coefficient matrix of Eq.~\eqref{eq:rad_mat} in inverse powers of $x$ yields
\begin{equation}\label{eq:far_exp}
\left[\partial_x - \sum_{i\geq 0}\frac{\mathbf{F}_i}{x^i} \right]R = 0,
\end{equation}
where the first five coefficient matrices are explicitly
\begin{subequations}\label{eq:Fk_explicit}
\begin{align}
\mathbf{F}_0 &= \ii\omega M\sigma_3 - \mu M\sigma_2, \\
\mathbf{F}_1 &= \lambda\sigma_1 + \ii(2\omega M + qQ)\sigma_3 - \mu M\sigma_2, \\
\mathbf{F}_2 &= \ii\Big[\omega M(2 - \Qbar^2) - \abar m + qQ\Big]\sigma_3 - \frac{b^2}{2}\mu M\sigma_2, \\
\mathbf{F}_3 &= \frac{b^2}{2}\Big[\mathbf{F}_1 + \ii(2\omega M + qQ)\sigma_3\Big], \\
\mathbf{F}_4 &= \ii b^2\Big[\omega M(2 - \Qbar^2) - \abar m + qQ\Big]\sigma_3  - \frac{3b^4}{8}\mu M\sigma_2.
\end{align}
\end{subequations}
To systematically absorb higher-order $1/x^i$ ($i \ge 2$) interactions into an analytically solvable Whittaker equation, we apply a Laurent-series transformation
\begin{equation}
    R(x) = \mathbf{U}(x)\bar{R}(x)
\end{equation}
with
\begin{equation}\label{eq:U_laurent}
\mathbf{U}(x) = \mathbf{1} + \frac{\mathbf{U}_1}{x} + \frac{\mathbf{U}_2}{x^2} + \frac{\mathbf{U}_3}{x^3} + \frac{\mathbf{U}_4}{x^4} + \cdots.
\end{equation}
Such a transformation reformulates the equation with new coefficients
\begin{subequations}\label{eq:Fbar_rec}
\begin{align}
\bar{\mathbf{F}}_0 &= \mathbf{F}_0, \\
\bar{\mathbf{F}}_1 &= \mathbf{F}_1 + [\mathbf{F}_0, \mathbf{U}_1], \label{eq:Fbar1_rec}\\
\bar{\mathbf{F}}_2 &= \mathbf{F}_2 + [\mathbf{F}_1, \mathbf{U}_1] - \mathbf{U}_1[\mathbf{F}_0, \mathbf{U}_1] \nonumber\\
&\quad + [\mathbf{F}_0, \mathbf{U}_2] + \mathbf{U}_1, \label{eq:Fbar2_rec}\\
\bar{\mathbf{F}}_3 &= 2\mathbf{U}_2 + [\mathbf{F}_1, \mathbf{U}_2] - \mathbf{U}_2[\mathbf{F}_0, \mathbf{U}_1] + [\mathbf{F}_0, \mathbf{U}_3] \nonumber\\
&\quad + \mathbf{F}_2\mathbf{U}_1 + \mathbf{F}_3 - \mathbf{U}_1\bar{\mathbf{F}}_2, \label{eq:Fbar3_rec}\\
\bar{\mathbf{F}}_4 &= 3\mathbf{U}_3 + [\mathbf{F}_1, \mathbf{U}_3] - \mathbf{U}_3[\mathbf{F}_0, \mathbf{U}_1] + [\mathbf{F}_0, \mathbf{U}_4] \nonumber\\
&\quad + \mathbf{F}_2\mathbf{U}_2 + \mathbf{F}_3\mathbf{U}_1 + \mathbf{F}_4 - \mathbf{U}_1\bar{\mathbf{F}}_3 - \mathbf{U}_2\bar{\mathbf{F}}_2, \label{eq:Fbar4_rec}
\end{align}
\end{subequations}
and higher coefficients follow from the same recurrence. 

\begin{figure*}[t]
\centering
\includegraphics[width=0.65\textwidth]{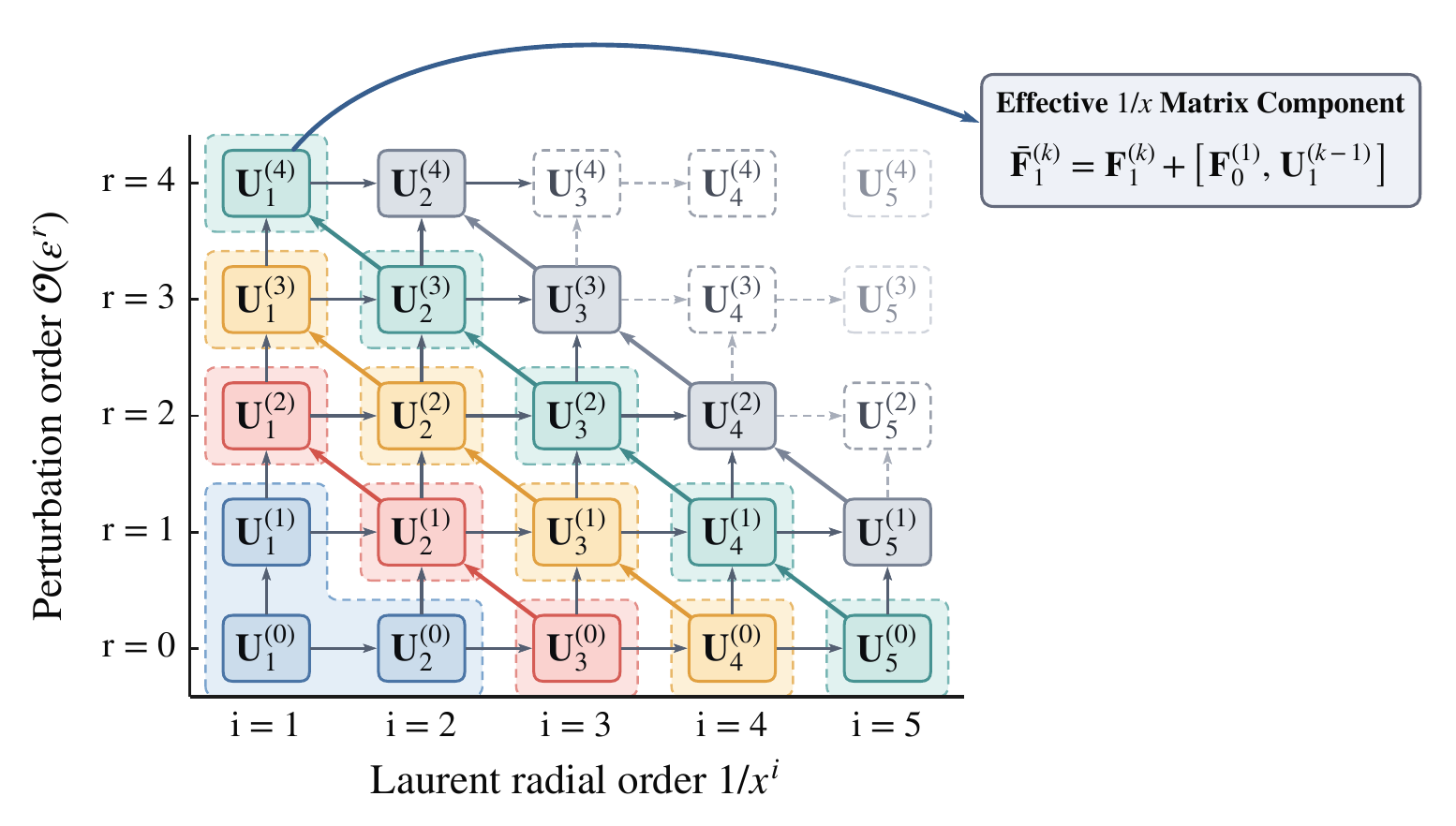}
\caption{Cascade structure of the perturbative Laurent-series transformation.
The arrows indicate how the coefficients depend on one another.
To determine the effective angular momentum $\telli$ through order $k$, we retain all
coefficients with $i+r\leq k$.
The three blue nodes are required at NLO.
The three additional red nodes are required at N2LO.}
\label{fig:cascade}
\end{figure*}

We expand the matrices in powers of the small coupling $\epsilon$ as
\begin{equation}\label{eq:eps_exp}
\bar{\mathbf{F}}_i = \sum_{k=0}^{\infty}\bar{\mathbf{F}}_i^{(k)}, \qquad \mathbf{U}_i = \sum_{k=0}^{\infty}\mathbf{U}_i^{(k)},
\end{equation}
where the superscripts indicate the perturbative order of each term.
Since $\mathbf{F}_1^{(0)} \sim \Ord(1)$, the transformation in Eq.~\eqref{eq:Fbar_rec} has a
triangular structure.
To match the solutions to the desired accuracy, we determine the transformed coefficient
$\tilde\bF_1$ through order $\Ord(\epsilon^k)$ using 
\begin{equation}
    \bar{\mathbf{F}}_1^{(k)} = \mathbf{F}_1^{(k)} + [\mathbf{F}_0^{(1)}. \mathbf{U}_1^{(k-1)}]
\end{equation}
It follows from Eq.~\eqref{eq:Fbar_rec} that determining $\bU^{k-1}_1$ requires the elimination
condition
\begin{equation}
    \tilde\bF_2 = 0,
\end{equation}
which in turn depends on $\bU_2^{(k-2)}$.
Repeating this argument, we find that we must determine all gauge matrices $\mathbf{U}_i^{(r)}$
with $i + r \le k$ and impose the elimination condition on $\tilde\bF_{k+1}$.
Figure~\ref{fig:cascade} illustrates this triangular dependence, which we call the
\emph{cascade structure}.
Each increase in perturbative order adds one diagonal $i + r = k$ to the linear system without
altering any previously determined lower-order solution.

We first determine $\mathbf{U}(x)$ and $\bar{\mathbf{F}}_1$ to the desired order.
Neglecting the remaining inverse powers of $x$ gives the following far-region equation
\begin{equation}\label{eq:far_approx}
\left(\partial_x - \bar{\mathbf{F}}_0 - \frac{\bar{\mathbf{F}}_1}{x}\right)\bar{R}_f = 0
\end{equation}
Section~\ref{sec:result} discusses the range of validity of this approximation.
We define the constant matrix $\mathbf{T}$ by
\begin{equation}\label{eq:T_ansatz}
\mathbf{T} = (1 - \ii s\sigma_2)(1 + g_1\sigma_1 + g_2\sigma_2).
\end{equation}
The constant matrix $\mathbf{T}$ defined in Eq.~\eqref{eq:T_ansatz} diagonalizes $\bar{\bF}_1$ as
follows 
\begin{equation}
    \bar{\bF}_1 \to \telli\sigma_3.
\end{equation}
The accuracy of the matched spectrum depends on that of the eigenvalue $\telli$.
Both the Laurent-series transformation and the diagonalization preserve the asymptotic behavior
at spatial infinity.
The parameters $p$ and $\nu$ are defined by the trace identities 
\begin{equation}\label{eq:p_nu_inv}
    \begin{aligned}
        2p^2 &= \tr(\mathbf{F}_0^2), \\ 
        -2p\nu &= \tr(\mathbf{F}_0\mathbf{F}_1),
    \end{aligned}
\end{equation}
which are invariant under both transformations. 

Evaluating the traces gives
\begin{equation}\label{eq:p_nu_explicit}
    \begin{aligned}
        p &= M\sqrt{\mu^2 - \omega^2}, \\ 
        \nu &= \frac{2(\omega M)^2 - (\mu M)^2 + \omega M qQ}{p}.
    \end{aligned}
\end{equation}
The transformed radial equations are therefore 
\begin{equation}\label{eq:far_whittaker_ode}
    \begin{aligned}
        \left(\partial_x + \frac{p\nu}{\telli} - \frac{\telli}{x}\right)\tilde{R}_f^+ &= -\ii\beta_+\tilde{R}_f^-, \\
        \left(\partial_x - \frac{p\nu}{\telli} + \frac{\telli}{x}\right)\tilde{R}_f^- &= -\ii\beta_-\tilde{R}_f^+.
    \end{aligned}
\end{equation}
The off-diagonal coefficients $\beta_\pm$ satisfy the exact identity
\begin{equation}\label{eq:beta_pm_id}
\frac{\ii\telli\beta_+}{p(\telli + \nu)}\,\frac{\ii\telli\beta_-}{p(\telli - \nu)} = 1.
\end{equation}
For bound states with $\omega \approx \mu - \Ord(\epsilon^2)\mu$, the scaling of $\beta_+$
depends on the parity label $s$.
In particular, we find
\begin{equation}\label{eq:beta_hierarchy}
\beta_+ \approx \begin{cases}
\Ord(\epsilon^3), & s = +1, \\
-2\mu M \sim \Ord(\epsilon), & s = -1,
\end{cases}
\end{equation}
and, imposing exponential decay at spatial infinity, we obtain the far-region solution
\begin{equation}\label{eq:Rf_sol}
\tilde{R}_f(x) = \begin{pmatrix}
W_{\nu,\telli - \frac{1}{2}}(2px) \\[5pt]
\dfrac{\ii p(\nu - \telli)}{\telli\beta_+}\,W_{\nu,\telli + \frac{1}{2}}(2px)
\end{pmatrix},
\end{equation}
up to a normalization factor.

\subsection{Hypergeometric solution in the near region}

We now return to the full radial equation~\eqref{eq:rad_mat} and apply the composite transformation
\begin{equation}\label{eq:S_def}
R(x) = \mathbf{U}(x)\mathbf{T}\tilde{R}(x) \equiv (1 - \ii s\sigma_2)\mathbf{S}(x)\tilde{R}(x).
\end{equation}
The original Eq.~\eqref{eq:rad_mat} transforms accordingly.
Near the outer horizon $x \to b^+$, we expand in $x-b$ and retain the singular term and the
leading angular and mass terms.
This gives
\begin{align}\label{eq:near_S_ode}
\Bigg[\sqrt{x^2 - b^2}\,\partial_x &+ \frac{\ii s\Omega_h}{\sqrt{x^2 - b^2}}\big(\mathbf{S}^{-1}(b)\sigma_1\mathbf{S}(b)\big) \nonumber\\
&- \mathbf{S}^{-1}(b)(\ell\sigma_3 - \mu r_+\sigma_2)\mathbf{S}(b) \nonumber\\
&+ \Ord(x-b)\Bigg]\tilde{R} = 0.
\end{align}
The near-horizon frequency--charge parameter is
\begin{equation}\label{eq:Om_h}
    \Omega_h = \frac{\omega(r_+^2+a^2) - am + qQr_+}{M}.
\end{equation}

In the Laurent series~\eqref{eq:U_laurent}, fixing $\bar{\mathbf{F}}_1$ to any finite order
constrains only finitely many coefficients $\mathbf{U}_j$.
We use the remaining freedom in the transformation to impose $\mathbf{S}(b) = \mathbf{I}$.
We neglect the mass term $\mu r_+\sigma_2$ and make the replacement
\begin{equation}\label{eq:near_ell_approx}
\ell\sigma_3 \approx \telli\sigma_3,
\end{equation}
so that Eq.~\eqref{eq:near_S_ode} reduces to the following solvable near-horizon equation
\begin{equation}\label{eq:near_approx}
\left(\sqrt{x^2 - b^2}\,\partial_x + \frac{\ii s\Omega_h}{\sqrt{x^2 - b^2}}\sigma_1 - \telli\sigma_3\right)\tilde{R}_h = 0.
\end{equation}
Imposing a purely ingoing boundary condition at the outer horizon $x \to b$, we obtain the exact
solution of Eq.~\eqref{eq:near_approx} in terms of Gauss hypergeometric functions 
\begin{equation}\label{eq:Rh_sol}
    \tilde R_h = (1-is\sigma_2)\left(\frac{x-b}{x+b}\right)^{-\frac{i\Omega_h}{2b}}
\begin{pmatrix}
	\frac{s}{\tilde\ell}(1-\frac{2i\Omega_h}{b})F^{-\tilde\ell,\;\tilde\ell}_{\frac12-\frac{i\Omega_h}{b}}(\frac{b-x}{2b}) \\
	\sqrt{\frac{x^2}{b^2}-1}\;F^{1-\tilde\ell,1+\tilde\ell}_{\frac32-\frac{i\Omega_h}{b}}(\frac{b-x}{2b})
\end{pmatrix}
\end{equation}
up to an overall normalization.

\subsection{Matching in the overlap region}

In the overlap region, the solutions in Eqs.~\eqref{eq:Rf_sol} and~\eqref{eq:Rh_sol} have the
same two-branch asymptotic form
\begin{equation}
    R_{f/h} \to
    \kappa_{f/h}\, x^{-\telli} \begin{pmatrix}0 \\ 1\end{pmatrix} +
    x^{+\telli} \begin{pmatrix}1 \\ 0\end{pmatrix},
\end{equation}
up to the normalization of each solution.
The two solutions differ in the ratio of their branch coefficients.
We find 
\begin{subequations}\label{eq:kappa_fh}
\begin{align}
    \kappa_f &\approx s\,\frac{(2p)^{-2\telli - s}}{(2\ii\mu M)^{-s}}\,\frac{\Gamma\!\left(\frac{1+s}{2} + 2\telli\right)}{\Gamma\!\left(\frac{1-s}{2} - 2\telli\right)}\,\frac{\Gamma\!\left(\frac{1-s}{2} - \telli - \nu\right)}{\Gamma\!\left(\frac{1+s}{2} + \telli - \nu\right)}, \label{eq:kappa_f}\\
    \kappa_h &= s\,(2b)^{2\telli}\,\frac{\Gamma(\telli)\Gamma(-2\telli)\Gamma\!\left(\frac{1}{2} + \telli - \frac{\ii\Omega_h}{b}\right)}{\Gamma(2\telli)\Gamma(-\telli)\Gamma\!\left(\frac{1}{2} - \telli - \frac{\ii\Omega_h}{b}\right)}. \label{eq:kappa_h}
\end{align}
\end{subequations}
We obtain a single expression for $\kappa_f$ for both parities by using the product
identity~\eqref{eq:beta_pm_id} and the leading behavior of the off-diagonal coefficients in
Eq.~\eqref{eq:beta_hierarchy}. 

The two approximate solutions match when
\begin{equation}\label{eq:match_cond}
    \kappa_f = \kappa_h.
\end{equation}
Near a pole of the gamma function, we parameterize the matching condition as
\begin{equation}\label{eq:pole_cond}
\frac{1+s}{2} + \telli - \nu = -n + \delta(\omega),
\end{equation}
where $n = 0, 1, \dots$ is the radial overtone number and $\delta(\omega)$ is a small complex
shift induced by the horizon.
Substituting Eq.~\eqref{eq:pole_cond} into Eq.~\eqref{eq:match_cond} and expanding the gamma
function near its pole, we obtain
\begin{equation}\label{eq:delta_expr}
    \begin{aligned}
        \delta(\omega) \approx \frac{(-1)^n}{n!}\frac{(4pb)^{2\telli + s}}{(4\ii b\mu M)^s}\frac{\Gamma(\telli)\Gamma(-2\telli)\Gamma\!\left(\frac{1-s}{2} - 2\telli\right)}{\Gamma(2\telli)\Gamma(-\telli)\Gamma\!\left(\frac{1+s}{2} + 2\telli\right)} & \\
        \ \times \frac{\Gamma\!\left(\frac{1}{2} + \telli - \frac{\ii\Omega_h}{b}\right)}{\Gamma(-n - 2\telli - s)\Gamma\!\left(\frac{1}{2} - \telli - \frac{\ii\Omega_h}{b}\right)} &.
    \end{aligned}
\end{equation}
Using the definition of $\nu$ in Eq.~\eqref{eq:p_nu_explicit}, we recast Eq.~\eqref{eq:pole_cond}
as a master equation for the spectrum
\begin{equation}\label{eq:master_spec}
    \omega^2 = \mu^2 - \left[\frac{(2\omega^2 - \mu^2)M + \omega qQ}{n + \frac{1+s}{2} + \telli - \delta(\omega)}\right]^2.
\end{equation}
Given $\telli(\omega)$ to a specified perturbative order in $\epsilon$, we can solve
Eq.~\eqref{eq:master_spec} perturbatively for the complex QBS spectrum to the corresponding
accuracy.

\section{Order-by-Order Spectrum and Quantitative Benchmarks}\label{sec:result}

In this section, we apply the matrix-matching method order by order to determine the fine
structure, hyperfine splitting, and decay rates of the quasi-bound states.
We compare our predictions with continued-fraction calculations \cite{Dolan:2015eua} and quantify
the splitting between co- and counter-rotating modes discussed in Ref.~\cite{Ternov:1980st}. 


\subsection{Leading-order approximation}\label{sec:lo_imp}

The simplest realization of the matrix matching is to omit the $\bF_{k\geq2}$ terms while approximating 
\begin{equation}
    \tilde\bF_1 \approx (\ell + \varepsilon)\sigma_1.
\end{equation}
Here, the regulator $\varepsilon$ keeps the gamma functions in the expression for the imaginary
part of the frequency away from their poles \cite{Bao:2023xna, Chen:2025enc}.
The approximate Whittaker solution remains valid in the range $x>\sqrt{\ell/\mu M}$. 

The near-region hypergeometric solution is valid for $x<\ell/\mu M$.
Matching it to the Whittaker solution in the overlap region gives the leading-order spectrum.
We solve Eq.~\eqref{eq:master_spec} iteratively and take the limit $\varepsilon\to0$ at the end.
This gives 
\begin{equation}\label{eq:spec_lo}
    \begin{aligned}
        \frac{\omega_{\mathrm{LO}}}{\mu} \approx 1 - \frac{(\mu M+qQ)^2}{2\nbar^2} - i(b\mu M)^{2\ell}(\mu M+qQ)^{2\ell + 2 + s} &\\
        \times \frac{(n + 2\ell + s)!\prod_{k=0}^{\ell-1}\left[1 + \frac{\Omega_{h0}^2}{b^2(k+1/2)^2}\right]}{n!\nbar^{2\ell + 3 + s}\big[(2\ell - \frac{1-s}2)!\big]^2} &.
    \end{aligned}
\end{equation}
This result agrees with Ref.~\cite{Ternov:1980st}.
At this order, the real part of the spectrum is hydrogenic and contains no post-Newtonian
corrections.
The imaginary part of the frequency scales as 
\begin{equation}
    {\rm Im}\;\omega_{LO} \sim \Ord\left(\epsilon^{4\ell + 2 + s}\right).
\end{equation}
The dependence on $b$ also enters through the horizon factor in Eq.~\eqref{eq:spec_lo}.
In the weak-coupling regime, hydrogenic binding requires $\mu M + qQ > 0$.
The absence of classical Dirac superradiance follows separately from the horizon flux.

\subsection{Next-to-leading-order spectrum and resolution of fine-structure splitting}\label{sec:nlo}

A first refinement is to retain the full matrix $\bF_1$, which yields the effective angular
momentum
\begin{equation}\label{eq:nlo_incomplete}
\begin{aligned}
    \telli^{(2)}_{\rm incomplete} &= \sqrt{\lambda^2 + (\mu M)^2 - (2\omega M + qQ)^2}, \\
    &\approx \ell + s\lambda^{(1)} + s\lambda^{(2)} \\
    &\quad\ - \frac{(\mu M+qQ)(3\mu M+qQ)}{2\ell} + \Ord(\epsilon^3).
\end{aligned}
\end{equation}
This estimate improves the analytic result for spherically symmetric spacetimes with $a=0$
\cite{Chen:2025enc, Chen:2026twf}.
For a rotating black hole, however, the first-order correction $\lambda^{(1)}$ to $\lambda$ makes
this approximation inadequate.
The resulting spurious splitting at third order is inconsistent with the numerical results of
Ref.~\cite{Dolan:2015eua}.
This discrepancy points to incomplete power counting in the estimate above and motivates a
systematic higher-order calculation.

According to the cascade power-counting rule, determining $\telli$ through $\Ord(\epsilon^2)$
requires the post-Newtonian corrections contained in $\bF_2$ and $\bF_3$.
We therefore impose the following conditions
\begin{equation}\label{eq:nlo_constraints}
    \bar{\mathbf{F}}_2 = 0, \qquad \bar{\mathbf{F}}_3^{(0)} = 0
\end{equation}
to determine $\bU_1$ and $\bU_2$ to the required accuracy.
After the transformation, the remaining terms 
\begin{equation}
    \frac{\bar\bF_3^{(1)}}{x^3} + \frac{\bar\bF_{4}}{x^4} + \dots
\end{equation}
are neglected so that the approximate equation can be solved analytically.
The estimated range of validity of the far-region solution becomes $x>1/(\mu M)^{1/3}$, while
that of the near-region solution remains unchanged.

To simplify the calculation, we expand the Laurent coefficient matrices in the Pauli basis as 
\begin{equation}\label{eq:U_pauli}
    \begin{aligned}
        \bU_1 &= u_{11}\sigma_1 + u_{12}\sigma_2 + iu_{13}\sigma_3, \\
        \bU_{j\geq2} &= u_{j0}\bI + u_{j1}\sigma_1 + u_{j2}\sigma_2 + iu_{j3}\sigma_3. 
    \end{aligned}
\end{equation}
The scalar coefficients $u_{ji}$ follow successively from the conditions in
Eq.~\eqref{eq:nlo_constraints}.
Appendix~\ref{app:cascade} gives the details.
A key result is the exact cancellation of the first-order correction to $\lambda$ by the radial
transformation, as shown by 
\begin{equation}\label{eq:ang_rad_cancel}
    \lambda^{(1)} + 2\omega Mu_{12}^{(0)} + 2\mu Mu_{13}^{(0)} = 0.
\end{equation}
Thus, the effective angular momentum receives no first-order correction, and its NLO expression
is 
\begin{equation}\label{eq:telli_nlo}
    \begin{aligned}
        \telli_{\mathrm{NLO}} &= \ell - \frac{(\mu M+qQ)(3\mu M+qQ)}{2\ell} \\
        &\quad - \frac{(2\ell\omega M - s\mu M)\big[\omega M(1 - \Qbar^2) + 2(\omega M + qQ)\big]}{4\ell^2 - 1} \\
        &\quad + \frac{\ell p^2(1 - \Qbar^2)}{4\ell^2 - 1} + \Ord(\epsilon^3).
    \end{aligned}
\end{equation}
The first two terms reproduce the threshold expansion of Eq.~\eqref{eq:nlo_incomplete} for a
nonrotating black hole.
The remaining terms arise from the radial transformation.
For weakly bound states near the mass threshold, $p^2\sim\Ord(\epsilon^4)$, so the last term is
further suppressed. 

Thus, the solution of Eq.~\eqref{eq:master_spec} reveals the correct relativistic fine-structure shift at $\Ord(\epsilon^4)$ as follows:
\begin{equation}
    \begin{aligned}
        \frac{\omega_{\rm NLO}}{\mu} &\approx 1 - \frac{(\mu M + qQ)^2}{2\nbar^2} + \Delta\omega_{R}^{(4)} - i(4b\mu M)^{2\telli_{\rm 0}} \\
        &\quad\ \times (\mu M + qQ)^{2\telli_{\rm 0}+2+s}\left(1-\Delta\omega_{I}^{(2)}\right)\Gamma_{n\telli_{\rm 0}s},
    \end{aligned}
\end{equation}
where $\telli_0$ denotes the NLO effective angular momentum $\telli_{\rm NLO}(\mu)$ evaluated at
$\omega=\mu$.
We define 
\begin{equation}
    \begin{aligned}
        \Gamma_{n\tilde\ell_0 s} = \frac{(-1)^{n+\frac{1+s}{2}}\Gamma(\frac{1-s}{2}-2\telli_0)}{n!\nbar^{2\telli_0+3+s}\Gamma(-n-2\telli_0-s)\Gamma(\frac{1+s}{2}+2\telli_0)} &\\
        \ \times \frac{\Gamma(\telli_0)\Gamma(-2\telli_0)\Gamma(\frac12+\telli_0-\frac{i\Omega_{h0}}{b})}{\Gamma(2\telli_0)\Gamma(-\telli_0)\Gamma(\frac12-\telli_0-\frac{i\Omega_{h0}}{b})} &.
    \end{aligned}
\end{equation}
The corrections are
\begin{subequations}
    \begin{equation}\label{eq:nlo_re}
        \begin{aligned}
            \Delta\omega_R^{(4)} = \frac{(\mu M+qQ)^3}{\nbar^3}\Bigg(\frac{15\mu M + 3qQ}{8\nbar} - {\cal D}_{\ell s} \Bigg)&,
        \end{aligned}
    \end{equation}
    \begin{equation}\label{eq:nlo_im}
        \begin{aligned}
            \Delta\omega_I^{(2)} = \frac{3(\mu M+qQ)}{\nbar}\Bigg(\frac{5\mu M + qQ}{2\nbar} - {\cal D}_{\ell s} \Bigg) &,
        \end{aligned}
    \end{equation}
\end{subequations}
with 
\begin{equation}
    {\cal D}_{\ell s} = \frac{3\mu M + qQ}{2\ell} + \frac{2\mu M}{2\ell + s} + \frac{1 - \Qbar^2}{2\ell + s}\frac{(\mu M)^2}{\mu M+qQ},
\end{equation}
so that the dependence of Eq.~\eqref{eq:nlo_re} on $\ell$ and $s$ lifts the degeneracy of the
leading-order levels. 

At this order, the fine-structure splitting is independent of the black hole spin.
For a fixed principal quantum number $\nbar$, Eq.~\eqref{eq:nlo_re} lifts the degeneracy between
states with different angular quantum numbers.
The terms in $\mathcal{D}_{\ell s}$ that depend on $s$ split states with the same $\ell$ and
opposite parities.
In the spherically symmetric limit $a=0$, the complete NLO result agrees well with numerical
calculations of the fine structure in Reissner--Nordstr\"om spacetime, as discussed in our
previous work.
Table~\ref{tab:rn_comparison} shows the detailed comparison.
In the Schwarzschild limit $a=Q=0$, Eq.~\eqref{eq:nlo_re} reduces to 
\begin{equation}
    \Delta\omega_{R,{\rm Sch}}^{(4)} =  \frac{(\mu M)^4}{\nbar^4}\left(\frac{15}{8} - \frac{3\nbar}{2\ell} - \frac{3\nbar}{2\ell + s}\right),
\end{equation}
in agreement with the result of Dolan and Dempsey \cite{Dolan:2015eua}.

\begin{table*}[t]
\caption{Energy shift $B=\operatorname{Re}\omega - \mu$ and imaginary part
$\operatorname{Im}\omega$ of the quasi-bound frequencies for a Reissner--Nordstr\"om black hole
with $a = 0$ and $Q = 0.1M$.
The field parameters are $q = -0.1$ and $\mu M = 0.1$, and the principal quantum numbers are
$\nbar = 1, 2, 3$.}
\label{tab:rn_comparison}
\begin{ruledtabular}
{\scriptsize
\setlength{\tabcolsep}{2.6pt}
\begin{tabular}{ccccccccc}
State & $(\nbar,\ell,s)$ & $B_{\mathrm{prev}}M$ & $B_{\mathrm{NLO}}M$ & $B_{\mathrm{num}}M$ & $\operatorname{Im}\omega_{\mathrm{LO}}M$ & $\operatorname{Im}\omega_{\mathrm{prev}}M$ & $\operatorname{Im}\omega_{\mathrm{NLO}}M$ & $\operatorname{Im}\omega_{\mathrm{num}}M$ \\
\midrule
$1s_{1/2}$ & $(1,1,-)$ & $-4.0218\times 10^{-4}$ & $-4.2477\times 10^{-4}$ & $-4.2816\times 10^{-4}$ & $-1.138\times 10^{-6}$  & $-1.262\times 10^{-6}$  & $-1.814\times 10^{-6}$  & $-1.864\times 10^{-6}$  \\
$2p_{3/2}$ & $(2,2,-)$ & $-1.0107\times 10^{-4}$ & $-1.0202\times 10^{-4}$ & $-1.0203\times 10^{-4}$ & $-2.530\times 10^{-13}$ & $-2.738\times 10^{-13}$ & $-3.142\times 10^{-13}$ & $-3.261\times 10^{-13}$ \\
$2s_{1/2}$ & $(2,1,-)$ & $-1.0173\times 10^{-4}$ & $-1.0456\times 10^{-4}$ & $-1.0503\times 10^{-4}$ & $-1.423\times 10^{-7}$  & $-1.638\times 10^{-7}$  & $-2.281\times 10^{-7}$  & $-2.332\times 10^{-7}$  \\
$2p_{1/2}$ & $(2,1,+)$ & $-1.0173\times 10^{-4}$ & $-1.0268\times 10^{-4}$ & $-1.0273\times 10^{-4}$ & $-2.161\times 10^{-10}$ & $-2.532\times 10^{-10}$ & $-2.863\times 10^{-10}$ & $-3.146\times 10^{-10}$ \\
$3d_{5/2}$ & $(3,3,-)$ & $-0.4497\times 10^{-4}$ & $-0.4513\times 10^{-4}$ & $-0.4513\times 10^{-4}$ & $-1.012\times 10^{-20}$ & $-1.077\times 10^{-20}$ & $-1.178\times 10^{-20}$ & $-1.210\times 10^{-20}$ \\
$3p_{3/2}$ & $(3,2,-)$ & $-0.4503\times 10^{-4}$ & $-0.4531\times 10^{-4}$ & $-0.4531\times 10^{-4}$ & $-8.884\times 10^{-14}$ & $-9.698\times 10^{-14}$ & $-1.111\times 10^{-13}$ & $-1.153\times 10^{-13}$ \\
$3d_{3/2}$ & $(3,2,+)$ & $-0.4503\times 10^{-4}$ & $-0.4520\times 10^{-4}$ & $-0.4520\times 10^{-4}$ & $-2.499\times 10^{-17}$ & $-2.738\times 10^{-17}$ & $-2.980\times 10^{-17}$ & $-3.129\times 10^{-17}$ \\
$3s_{1/2}$ & $(3,1,-)$ & $-0.4523\times 10^{-4}$ & $-0.4606\times 10^{-4}$ & $-0.4620\times 10^{-4}$ & $-4.217\times 10^{-8}$  & $-4.877\times 10^{-8}$  & $-6.726\times 10^{-8}$  & $-6.838\times 10^{-8}$  \\
$3p_{1/2}$ & $(3,1,+)$ & $-0.4523\times 10^{-4}$ & $-0.4551\times 10^{-4}$ & $-0.4552\times 10^{-4}$ & $-7.590\times 10^{-11}$ & $-8.954\times 10^{-11}$ & $-1.011\times 10^{-10}$ & $-1.107\times 10^{-10}$ \\
\end{tabular}}
\end{ruledtabular}
\end{table*}

\subsection{Next-to-next-to-leading-order spectrum and hyperfine splitting}\label{sec:n2lo}

Black hole rotation also induces hyperfine splitting.
This splitting arises from frame dragging by the rotating black hole.
It distinguishes co- and counter-rotating modes with opposite signs of the azimuthal quantum
number $m$.
To calculate the hyperfine splitting and higher-order corrections to the decay rate, we extend
the cascade to $k = 3$, covering the region $i+r\leq 3$ in Fig.~\ref{fig:cascade}.
We impose the conditions
\begin{subequations}\label{eq:n2lo_constraints}
\begin{align}
    \bar{\mathbf{F}}_2 &= 0, \label{eq:n2lo_constraints_f1} \\ 
    \bar{\mathbf{F}}_3 &= \ii s\eta\,\delta_{1\ell}(\sigma_3 + \ii s\sigma_2), 
    \label{eq:n2lo_constraints_f2} \\ 
    \bar{\mathbf{F}}_4 &= 0. \label{eq:n2lo_constraints_f3}
\end{align}
\end{subequations}
For $\ell = 1$, the Laurent-series transformation leaves a residual term with a coefficient
$\eta$ of first order in the coupling. 

We now determine the three matrices on the $i+r=3$ diagonal, namely $\mathbf{U}_3^{(0)}$,
$\mathbf{U}_2^{(1)}$, and $\mathbf{U}_1^{(2)}$.
Appendix~\ref{app:cascade} gives their Pauli components.
For $\ell = 1$, the compatibility condition for Eq.~\eqref{eq:n2lo_constraints_f2} at order
$\Ord(\epsilon)$ uniquely fixes the residual coefficient as
\begin{equation}\label{eq:eta1_compat}
\eta^{(1)} = \frac{s}{4}(2\omega M + qQ)\left(1-\bar Q^2\right).
\end{equation}
The residual term may affect the spectrum at higher orders \cite{Kol:2011vg, Ivanov:2022hlo}.
Quantifying its contribution requires a separate analysis.
The perturbative solution leaves $u_{22}^{(1)}$ free.
We set $u_{22}^{(1)}=0$ to preserve the discrete symmetries of the original equation. 

In this gauge, the $\ell = 1$ and $\ell \ge 2$ branches yield the same expression through third
order, 
\begin{equation}\label{eq:telli3_full}
    \telli_{\mathrm{N2LO}} = \telli_{\mathrm{NLO}} + \frac{4\abar m}{\ell}\frac{\mathcal{P}_\ell}{(4\ell^2 - 1)^2} + \Ord(\epsilon^4),
\end{equation}
with 
\begin{equation}
    \begin{aligned}\label{eq:P_ell}
        \mathcal{P}_\ell &= (\omega M + qQ)\Big[(\omega M)^2 + 4\ell^2\omega M(2\omega M + qQ) \\
        &\qquad - 2s\ell\mu M(3\omega M + qQ)\Big] \\
        &\quad - p^2\Big[(10\ell^2 - 1)\omega M - 2s\ell\mu M + (6\ell^2 - 1)qQ\Big] \\
        &\quad - \frac{p^2(1 - \Qbar^2)}{4\ell^2 - 9}\Big[2\ell^2(4\ell^2 - 7)\omega M - s\ell(4\ell^2 - 3)\mu M\Big].
    \end{aligned}
\end{equation}
Near the quasi-bound-state threshold $\omega\approx\mu$, the expression above simplifies to 
\begin{equation}\label{eq:telli3_mu}
    \telli^{(3)} = \frac{4\abar m\mu M(\mu M+qQ)\big[(4\ell - s)\mu M + 2\ell qQ\big]}{\ell(4\ell^2 - 1)(2\ell + s)}.
\end{equation}
The terms cubic in the rotation parameter, including those proportional to $m^3$, cancel between
the angular and radial contributions.
This cancellation makes the third-order correction $\telli^{(3)}$ proportional to the product
$\abar m$ of the dimensionless spin parameter and the azimuthal quantum number, consistent with
the Wigner--Eckart theorem. 


Substituting $\telli_{\mathrm{N2LO}}$ into Eq.~\eqref{eq:master_spec} gives the following
higher-order estimate of the spectrum 
\begin{equation}
    \begin{aligned}
        \frac{\omega_{\rm N2LO}}{\mu} &\approx 1 - \frac{(\mu M + qQ)^2}{2\nbar^2} + \Delta\omega_{R}^{(4)} + \Delta\omega_{R}^{(5)} \\
        &\ - i(4b\mu M)^{2\telli_{\rm 0}} (\mu M + qQ)^{2\telli_{\rm 0}+2+s} &\\
        &\ \ \times \left(1+\Delta\omega_{I}^{(2)}+\Delta\omega_{I}^{(3)}+\Delta\omega_{I}^{(4)}\right)\Gamma_{n\telli_{\rm 0}s},
    \end{aligned}
\end{equation}
with
\begin{subequations}\label{eq:om_n2lo}
\begin{equation}\label{eq:om_n2lo_re}
    \Delta\omega_{R}^{(5)} = \frac{4\abar m\mu M(\mu M+qQ)^3}{\nbar^3}\frac{(4\ell - s)\mu M + 2\ell qQ}{\ell(4\ell^2 - 1)(2\ell + s)},     \\
\end{equation}
\begin{equation}\label{eq:om_n2lo_im}
\begin{aligned}
    \Delta\omega_{I}^{(4)}=\frac{6(\mu M+qQ)^2}{\nbar^2}\Bigg[\left( \mathcal{D}_{\ell s} - \frac{25\mu M + 5qQ}{8\bar{n}} \right)^2 \\
    - \frac{5\big(9(\mu M)^2 + 2\mu M qQ + (qQ)^2\big)}{64\bar{n}^2}
    \Bigg].        
\end{aligned}
\end{equation}
\end{subequations}
Here, $\telli_0$ denotes the effective angular momentum evaluated at $\omega=\mu$ through N2LO,
so that $\telli_0=\telli_{\rm N2LO}(\mu)$. 

\begin{figure}[t]
\centering
\includegraphics[width=\columnwidth]{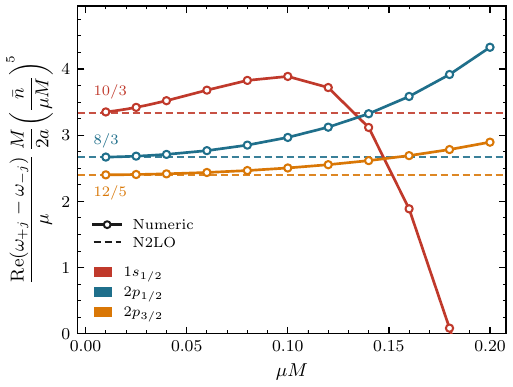}
\caption{Rescaled $\Ord(\epsilon^5)$ hyperfine splitting versus $\mu M$ for a slowly rotating
Kerr black hole with $a = 0.02M$ and $Q = q = 0$.}
\label{fig:hyperfine}
\end{figure}

The correction $\Delta\omega_{R}^{(5)}$ describes the gravitomagnetic hyperfine splitting.
For positive black hole spin and sufficiently weak coupling, Eq.~\eqref{eq:om_n2lo_re} predicts a
higher frequency for co-rotating modes ($m > 0$) than for their counter-rotating partners
($m < 0$).
Ternov \textit{et al.}~\cite{Ternov:1980st,Ternov:1988xy} first studied this effect
perturbatively, and Dolan and Dempsey~\cite{Dolan:2015eua} tested it numerically for Kerr black
holes.
The earlier analytic prediction disagreed with the numerical results.
In particular, the numerical results showed that even the $1s_{1/2}$ ground state splits at
$\Ord(\epsilon^5)$, contrary to the prediction of Ref.~\cite{Ternov:1988xy}.
Equation~\eqref{eq:om_n2lo_re} predicts the three limiting values shown by the dashed lines in
Fig.~\ref{fig:hyperfine}.
For the neutral Kerr black hole, all three numerical curves obtained with the matrix
continued-fraction method over the range $\mu M\in[0.025, 0.200]$ approach the predicted
intercepts as $\mu M$ decreases.

\begin{figure*}[tbp]
\centering
\includegraphics[width=0.96\textwidth]{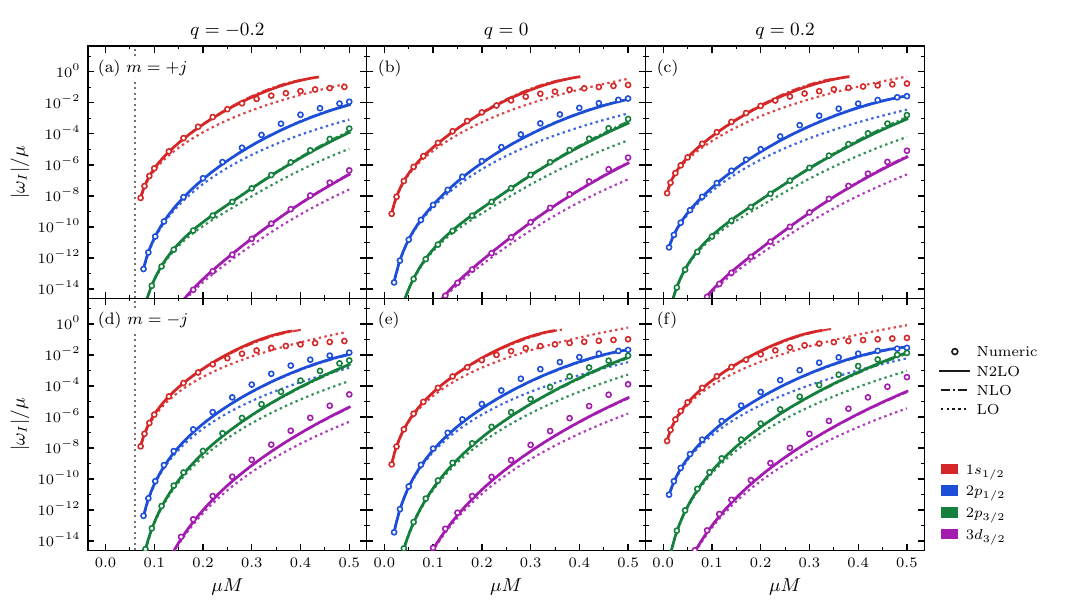}
\caption{Normalized decay rates $|\omega_I|/\mu$ of Dirac QBSs with $n = 0$ around a Kerr--Newman
black hole with $a = 0.5M$ and $Q = 0.3M$, plotted as functions of $\mu M$ up to $0.5$.
The top and bottom rows show co-rotating ($m = +j$) and counter-rotating ($m = -j$) modes,
respectively.
From left to right, the columns correspond to repulsive ($q = -0.2$), neutral ($q=0$), and
attractive ($q = +0.2$) interactions.
The curves show the analytic estimates, and the circles show the numerical results.
The vertical gray dotted lines in panels (a) and (d) mark the binding threshold $\mu M = |qQ|$.}
\label{fig:decay_multimode}
\end{figure*}

Figure~\ref{fig:decay_multimode} compares our analytic estimates of the decay rates with the
numerical results.
In the left panels, electrostatic repulsion balances gravity at $\mu M=-qQ$.
Below this threshold, the long-range interaction no longer supports hydrogenic bound states.
The higher-order predictions generally agree more closely with the numerical results than the
leading-order estimates do.
The NLO and N2LO predictions are difficult to distinguish on the scale of
Fig.~\ref{fig:decay_multimode}.

\begin{figure}[t]
\centering
\includegraphics[width=\columnwidth]{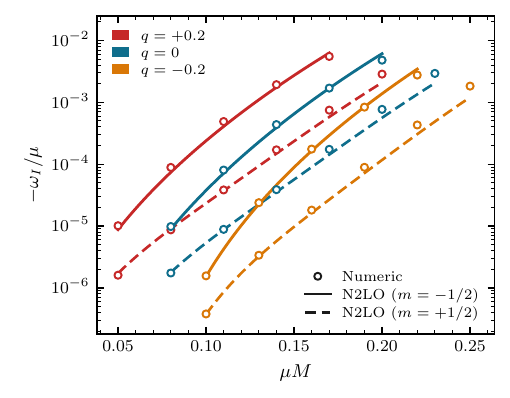}
\caption{Effect of the field charge $q$ and frame dragging on the decay rate of the $1s_{1/2}$
ground state for a Kerr--Newman black hole with $a=0.5M$ and $Q=0.3M$.}
\label{fig:charge_frame}
\end{figure}

In the far region, the electric charge enters the effective coupling $\mu M+qQ$ and affects both
the energy levels and the decay rates.
For the $1s_{1/2}$ ground state shown in Fig.~\ref{fig:charge_frame}, the attractive interaction
generally leads to faster decay than the neutral or repulsive interaction at the same $\mu M$ and
$m$.
Frame dragging also affects the decay rate through the horizon frequency parameter $\Omega_h$ in
Eq.~\eqref{eq:near_approx}.
For the parameters shown, rotation suppresses absorption for the co-rotating mode and enhances it
for the counter-rotating mode.
The difference can increase with black hole spin. 

\section{Conclusion}\label{sec:conclusion}

We developed a perturbative matrix-matching framework for the quasi-bound states of a massive,
electrically charged Dirac field in Kerr--Newman spacetime.
Working directly with the coupled first-order Chandrasekhar--Page radial system, we introduced a
Laurent-series transformation that eliminates subleading inverse powers of the radial coordinate
while preserving the asymptotic parameters $p$ and $\nu$.
The weak-coupling expansion organizes the constraints into a triangular recurrence that yields a
unified matching condition.
Solving the recurrence through N2LO recovers the leading-order spectrum and the known static
limits.
We lift the parity degeneracy in the Reissner--Nordstr\"om spectrum and recover the Schwarzschild
fine structure.
For Kerr--Newman black holes, we obtain hyperfine splitting even for the $s$-wave ground state.
We compare the predicted frequencies and decay rates with numerical results from the matrix
continued-fraction method in Schwarzschild, Reissner--Nordstr\"om, Kerr, and Kerr--Newman
spacetimes.
For rotating black holes, we consider both co- and counter-rotating modes.
The accuracy depends on the mode and coupling.
Both the far-field electromagnetic interaction and frame dragging near the horizon affect the
lifetimes.

These results provide a systematic analytic framework for estimating both the real and imaginary
parts of the quasi-bound frequencies of massive charged fermions around rotating charged black
holes.
Each successive order adds only a finite set of linear algebraic equations and leaves the
lower-order solutions unchanged.
The far-region calculation can be extended order by order, provided that resonant terms and
matching errors are controlled.
Further refinements of the near-horizon matching may improve the decay-rate estimates and extend
the method to other rotating spacetimes.

\begin{acknowledgments}
This work was supported in part by the National Natural Science Foundation of China (NSFC) under
Grant Nos. 12447105, 12147103, and 11821505, the National Key Research and Development Program of
China under Grant No. 2020YFC2201501, and the Strategic Priority Research Program of the Chinese
Academy of Sciences under Grant No.
XDB23030100.
\end{acknowledgments}

\appendix

\begin{widetext}

\allowdisplaybreaks[2]

\section{Perturbative expansion of the angular eigenvalue}
\label{app:angular-eigen}

In the spherically symmetric limit, the angular separation
constant reduces to $\lambda=s\ell$. For a rotating black hole,
its dependence on the field mass and frequency enters through
the dimensionless parameters $a\mu$ and $a\omega$.
In the weak-coupling regime considered in this work, the
separation constant admits a perturbative expansion
\begin{equation}\label{eq:lam_exp}
    \lambda = s\ell + \lambda^{(1)} + \lambda^{(2)}
    + \lambda^{(3)} + \mathcal{O}(\epsilon^4),
\end{equation}
where $\lambda^{(n)}=\mathcal{O}(\epsilon^n)$.
The perturbative coefficients were derived explicitly in
Ref.~\cite{Dolan:2009kj}. For completeness, we recast the
first three coefficients in our notation and express them
in the following compact forms:
\begin{subequations}\label{eq:lam_123}
\begin{align}
    \lambda^{(1)} &= -\frac{2\abar m(2s\ell\omega M-\mu M)}{4\ell^2-1},
    \label{eq:lam1}\\
    \lambda^{(2)} &= \frac{s\abar^2}{4}\sum_{\eta=\pm1}
    \frac{[(2\ell+\eta)^2-4m^2](\mu M+\eta s\omega M)^2}{(2\ell+\eta)^3},
    \label{eq:lam2}\\
    \lambda^{(3)} &= \abar^3 m\sum_{\eta=\pm1}
    \frac{[(2\ell+\eta)^2-4m^2](\mu M+\eta s\omega M)^2
    \left\{[(2\ell+\eta)^2-2]s\omega M-2\eta\mu M\right\}}
    {(2\ell+\eta)^5[(2\ell+\eta)^2-4]}.
    \label{eq:lam3}
\end{align}
\end{subequations}
Note that the odd-order coefficients are odd under
$m\to-m$, whereas the second-order coefficient is even.
This reflects the symmetry of the angular eigenvalue under simultaneous reversal of the black
hole spin and the sign of $m$.
Since $\lambda$ itself depends on $\omega$, its
perturbative expansion must be evaluated consistently
with the frequency expansion when solving the radial
matching condition order by order.

\section{Determination of the Laurent-series transformation}
\label{app:cascade}

In this appendix, we derive the Laurent-series transformation matrices defined in
Eqs.~\eqref{eq:U_laurent} and~\eqref{eq:U_pauli}.
The cascade structure introduced in Sec.~\ref{sec:method} shows that retaining
$\mathbf{U}_i^{(r)}$ with $i+r\leq 3$ suffices to determine the effective angular momentum
through $\Ord(\epsilon^3)$.
We therefore determine the transformation matrices successively from Eq.~\eqref{eq:Fbar_rec},
subject to the elimination conditions in Eq.~\eqref{eq:n2lo_constraints}. 

At leading order, the condition $\bar{\mathbf{F}}_2^{(0)}=0$
determines $\mathbf{U}_1^{(0)}$, whose Pauli components
are given by
\begin{subequations}\label{eq:U10_app}
\begin{align}
    u_{11}^{(0)} &= 0, \\
    u_{12}^{(0)} &= \frac{2s\ell\abar m}{4\ell^2-1}, \\
    u_{13}^{(0)} &= -\frac{\abar m}{4\ell^2-1}.
\end{align}
\end{subequations}
Combining these coefficients with the first-order
angular correction in Eq.~\eqref{eq:lam1}
immediately yields the cancellation relation
in Eq.~\eqref{eq:ang_rad_cancel}.

The subsequent condition $\bar{\mathbf{F}}_3^{(0)}=0$
determines the components of $\mathbf{U}_2^{(0)}$:
\begin{subequations}\label{eq:U20_app}
\begin{align}
    u_{20}^{(0)} &= \frac{\abar^2m^2}{2(4\ell^2-1)}, \\
    u_{21}^{(0)} &= s\ell
    \left(\frac{\abar^2m^2}{4\ell^2-1}
    -\frac{b^2}{4}\right), \\
    u_{22}^{(0)} &= u_{23}^{(0)}=0.
\end{align}
\end{subequations}
For $\ell\geq 2$, the last two components vanish
as a consequence of the elimination condition.
For $\ell=1$, the corresponding algebraic system
becomes degenerate and only fixes the combination
$u_{23}^{(0)}+s u_{22}^{(0)}=0$.
We choose $u_{22}^{(0)}=0$ to preserve the discrete
symmetry of the radial system, so that
Eq.~\eqref{eq:U20_app} applies to all $\ell\geq 1$.

With $\mathbf{U}_1^{(0)}$ and $\mathbf{U}_2^{(0)}$
determined, imposing $\bar{\mathbf{F}}_4^{(0)}=0$
gives $u_{30}^{(0)}=u_{31}^{(0)}=0$ and
\begin{subequations}\label{eq:U30_app}
\begin{align}
    u_{32}^{(0)}
    &=
    \frac{s\ell\abar m
    [16\abar^2m^2+b^2(12\ell^2-11)]}
    {4(4\ell^2-1)(4\ell^2-9)},
    \\
    u_{33}^{(0)}
    &=
    -\frac{
    \abar m[2s\ell u_{21}^{(0)}
    +3(u_{20}^{(0)}+b^2)]
    +4\ell^2b^2u_{13}^{(0)}
    }{4\ell^2-9}.
\end{align}
\end{subequations}
This completes the zeroth-order part of the cascade
at the required precision.

We next proceed to $\Ord(\epsilon)$.
Using the previously determined zeroth-order coefficients
and the cancellation relation in Eq.~\eqref{eq:ang_rad_cancel},
the condition $\bar{\mathbf{F}}_2^{(1)}=0$ gives
$u_{10}^{(1)}=0$ and
\begin{subequations}\label{eq:U11_app}
\begin{align}
    u_{11}^{(1)}
    &=
    -2\Big[
    \omega M(2u_{12}^{(0)}+u_{22}^{(0)})
    +\mu M(u_{13}^{(0)}-s u_{22}^{(0)})
    +qQ u_{12}^{(0)}
    \Big],
    \\
    u_{12}^{(1)}
    &=
    -\frac{2}{4\ell^2-1}
    \Bigg\{
    \omega M\left[(4\ell^2+1)u_{12}^{(0)}u_{13}^{(0)}
    +u_{21}^{(0)}\right]
    +s\ell[\omega M(2-\Qbar^2)+qQ]
    +\mu M\left[(4\ell^2+1)(u_{13}^{(0)})^2
    +2s\ell u_{21}^{(0)}+\frac{b^2}{4}\right]
    \Bigg\},
    \\
    u_{13}^{(1)}
    &=
    \frac{1}{4\ell^2-1}
    \Big\{
    \omega M[4s\ell u_{21}^{(0)}
    -4(u_{12}^{(0)})^2+2-\Qbar^2]
    +\mu M\left[2u_{21}^{(0)}
    -4u_{12}^{(0)}u_{13}^{(0)}+s\ell b^2\right]
    +qQ
    \Big\}.
\end{align}
\end{subequations}
The components of $\mathbf{U}_2^{(1)}$ are subsequently
determined by the first-order part of
Eq.~\eqref{eq:n2lo_constraints_f2}.
Since the residual term on the right-hand side of this equation has no component along either the
identity matrix or $\sigma_1$, the corresponding coefficients have a common expression for all
$\ell\geq 1$
\begin{subequations}\label{eq:U21_01_app}
\begin{align}
    u_{20}^{(1)}
    &=
    \omega M\bigg[
    u_{12}^{(0)}u_{21}^{(0)}
    +\bigg(1-\frac{1}{2}\Qbar^2\bigg)u_{13}^{(0)}
    \bigg]
    +\mu M\bigg[
    u_{13}^{(0)}u_{21}^{(0)}
    +\frac{b^2}{4}u_{12}^{(0)}
    \bigg]
    +\frac{qQ}{2}u_{13}^{(0)}
    -\frac{\abar m}{2}u_{13}^{(1)},
    \\
    u_{21}^{(1)}
    &=
    \omega M\big[
    u_{20}^{(0)}u_{12}^{(0)}
    -\frac{1+\abar^2}{2}u_{12}^{(0)}
    -2u_{22}^{(0)}-u_{32}^{(0)}
    \big]
    +\mu M\bigg[
    \bigg(u_{20}^{(0)}+\frac{b^2}{4}\bigg)u_{13}^{(0)}
    -u_{23}^{(0)}-u_{33}^{(0)}
    \bigg]
    -\frac{qQ}{2}(u_{12}^{(0)}+2u_{22}^{(0)})
    +\frac{\abar m}{2}u_{12}^{(1)}.
\end{align}
\end{subequations}

The determination of the remaining two components,
$u_{22}^{(1)}$ and $u_{23}^{(1)}$, requires a separate
treatment of the $\ell\geq 2$ and $\ell=1$ sectors.
For $\ell\geq 2$, the algebraic system is nondegenerate,
and the solution is unique:
\begin{subequations}\label{eq:U21_23_app}
\begin{align}
    u_{22}^{(1)}
    &=
    \mu M\left(\frac{b^2}{4}-2u_{20}^{(0)}\right)
    -\frac{s\ell(2\omega M+qQ)}{\ell^2-1}
    \left(6u_{20}^{(0)}+\frac{b^2}{4}\right),
    \\
    u_{23}^{(1)}
    &=
    \frac{2\omega M+qQ}{\ell^2-1}
    \left[
    6\ell^2u_{20}^{(0)}
    +\frac{(2-\ell^2)b^2}{4}
    \right].
\end{align}
\end{subequations}
For $\ell=1$, however, the equation becomes
singular, and complete elimination of
$\bar{\mathbf{F}}_3^{(1)}$ is no longer possible.
Retaining the remnant prescribed by
Eq.~\eqref{eq:n2lo_constraints_f2} renders the system
compatible and fixes its amplitude according to
Eq.~\eqref{eq:eta1_compat}.
The resulting solution contains one free parameter,
which we take to be $u_{22}^{(1)}$, with
\begin{equation}\label{eq:U21_e1_app}
    u_{23}^{(1)}
    =
    \omega M\left(6u_{20}^{(0)}-\frac{3}{4}b^2\right)
    -\mu M u_{21}^{(0)}
    +qQ\left(3u_{20}^{(0)}-\frac{3}{8}b^2\right)
    -s u_{22}^{(1)}.
\end{equation}
Consistent with the gauge choice adopted in
Sec.~\ref{sec:n2lo}, we set $u_{22}^{(1)}=0$.

Finally, at $\Ord(\epsilon^2)$, only
$\mathbf{U}_1^{(2)}$ is required to complete the
cascade through $i+r\leq 3$.
Substituting the lower-order coefficients into
Eq.~\eqref{eq:Fbar2_rec} and imposing
$\bar{\mathbf{F}}_2^{(2)}=0$, we obtain
$u_{10}^{(2)}=0$ and
\begin{subequations}\label{eq:U12_app}
\begin{align}
    u_{11}^{(2)}
    &=
    -2(\omega M-2s\ell\mu M)u_{13}^{(0)}u_{11}^{(1)}
    -2(2\omega M+qQ)u_{12}^{(1)}
    -2\mu M(u_{13}^{(1)}+u_{23}^{(1)})
    -2\omega M u_{22}^{(1)},
    \\
    u_{12}^{(2)}
    &=
    \frac{2}{4\ell^2-1}
    \Big[
    (4\ell^2+1)\lambda^{(2)}u_{13}^{(0)}
    -(\omega M+qQ)u_{11}^{(1)}
    -(\omega M+2s\ell\mu M)\left(u_{21}^{(1)}+u_{11}^{(1)}
    -u_{13}^{(0)}u_{12}^{(1)}
    -2s\ell u_{13}^{(0)}u_{13}^{(1)}\right)
    \Big],
    \\
    u_{13}^{(2)}
    &=
    \frac{2}{4\ell^2-1}
    \Big[
    2\lambda^{(2)}u_{12}^{(0)}
    +2s\ell(\omega M+qQ)u_{11}^{(1)}
    +(2s\ell\omega M+\mu M)
    \left(u_{21}^{(1)}+u_{11}^{(1)}
    -u_{13}^{(0)}u_{12}^{(1)}
    -2s\ell u_{13}^{(0)}u_{13}^{(1)}\right)
    \Big],
\end{align}
\end{subequations}
where $\lambda^{(2)}$ is given in Eq.~\eqref{eq:lam2}.

The above coefficients complete the Laurent-series
transformation required for the N2LO spectrum.
Inserting them into Eq.~\eqref{eq:Fbar1_rec}, we
construct the transformed coefficient matrix
$\bar{\mathbf{F}}_1$ through $\Ord(\epsilon^3)$.
Its positive-branch eigenvalue,
\begin{equation}
    \telli
    =
    \sqrt{\frac{1}{2}
    \tr(\bar{\mathbf{F}}_1^2)},
\end{equation}
is then expanded consistently in $\epsilon$,
yielding the NLO and N2LO expressions in
Eqs.~\eqref{eq:telli_nlo} and~\eqref{eq:telli3_full},
respectively, with $\mathcal{P}_\ell$ given in
Eq.~\eqref{eq:P_ell}.
Although the transformation matrices differ between the $\ell=1$ and $\ell\geq 2$ sectors, the
same expression for the effective angular momentum applies to both through this order.

\section{Matrix continued-fraction method}
\label{app:cf}

To benchmark our analytic results, we compute the angular eigenvalue $\lambda(a\omega,a\mu)$
using the spherical-harmonic continued-fraction method \cite{Dolan:2009kj} and the spectrum using
the matrix continued-fraction method \cite{Dolan:2015eua}.

With the Frobenius variable $u=(r-r_+)/(r-r_-)$, we factor out the asymptotic behavior at the horizon and spatial infinity through the ansatz
\begin{equation}\label{eq:cf_ansatz}
    \begin{pmatrix} R_1\\ R_2 \end{pmatrix}
    =
    \ee^{-p r}(r-r_-)^\nu
    u^{-\frac{\ii\Omega_h}{2bM}}
    \begin{pmatrix}
        \sqrt{u} & 0\\
        0 & 1
    \end{pmatrix}
    \sum_{k=0}^{\infty}\boldsymbol{\xi}_k u^k,
\end{equation}
where $\boldsymbol{\xi}_k=(\xi_{k,1},\xi_{k,2})^{\mathrm T}$.
Substituting Eq.~\eqref{eq:cf_ansatz} into the radial equations~(\ref{eq:rad_r}a)
and~(\ref{eq:rad_r}b), we obtain the three-term recurrence relation
\begin{equation}\label{eq:cf_recurrence}
    \mathbf{A}_k\boldsymbol{\xi}_k
    +\mathbf{B}_{k-1}\boldsymbol{\xi}_{k-1}
    +\mathbf{C}_{k-2}\boldsymbol{\xi}_{k-2}=0.
\end{equation}
For completeness, we set $\boldsymbol{\xi}_k=0$ for $k<0$. The matrix-valued coefficients are given by
\begin{subequations}\label{eq:cf_matrices}
\begin{align}
    \mathbf{A}_k
    &=
    \begin{pmatrix}
        k+\dfrac{1}{2}-\dfrac{\ii\Omega_h}{b}
        & -\lambda-\ii\mu r_+\\
        0 & k
    \end{pmatrix},
    \\
    \mathbf{B}_k
    &=
    \begin{pmatrix}
        \nu+2b p-1-2k
        +\ii\left(\dfrac{2\Omega_h}{b}-2\omega r_+-qQ\right)
        & \lambda+\ii\mu r_-\\
        -\lambda+\ii\mu r_+
        & \nu+2b p-2k+\ii(2\omega r_++qQ)
    \end{pmatrix},
    \\
    \mathbf{C}_k
    &=
    \begin{pmatrix}
        k+\dfrac{1}{2}-\nu
        +\ii\left(2\omega M+qQ-\dfrac{\Omega_h}{b}\right)
        & 0\\
        \lambda-\ii\mu r_-
        & k-\nu-\ii(2\omega M+qQ)
    \end{pmatrix}.
\end{align}
\end{subequations}

Step matrices $\mathbf{T}_k$ are introduced through $\boldsymbol{\xi}_{k+1}=\mathbf{T}_k\boldsymbol{\xi}_k$. Hence, the recurrence relation can be rewritten as
\begin{equation}\label{eq:cf_step}
    \mathbf{C}_k\mathbf{T}_k^{-1}
    +\mathbf{B}_{k+1}
    +\mathbf{A}_{k+2}\mathbf{T}_{k+1}=0.
\end{equation}
In the matrix continued-fraction method, the forward and backward recursions for the step
matrices are 
\begin{subequations}\label{eq:cf_iteration}
\begin{align}
    \mathbf{T}_{k+1}^{(f)}
    &=
    -\mathbf{A}_{k+2}^{-1}
    \left[
    \mathbf{B}_{k+1}
    +\mathbf{C}_k(\mathbf{T}_k^{(f)})^{-1}
    \right],
    \\
    \mathbf{T}_k^{(b)}
    &=
    -\left[
    \mathbf{B}_{k+1}
    +\mathbf{A}_{k+2}\mathbf{T}_{k+1}^{(b)}
    \right]^{-1}\mathbf{C}_k,
\end{align}
\end{subequations}
respectively.
We match the two recursions at a chosen index $k+1$ (written as $n+1$ below) to obtain 
\begin{equation}
    \det\left(    \mathbf{C}_n(\mathbf{T}_n^{(f)})^{-1}
    +\mathbf{B}_{n+1}
    +\mathbf{A}_{n+2}\mathbf{T}_{n+1}\right) = 0.
\end{equation}
We find candidate eigenfrequencies by solving Eq.~(C6) in the complex frequency plane. 

To improve convergence, we extend Nollert's asymptotic treatment of the continued-fraction
remainder \cite{Nollert:1993zz} to the matrix recurrence.
The backward
recurrence is initialized using the large-$N$ asymptotic expansion
\begin{equation}\label{eq:cf_tail}
    \mathbf{T}_N^{(b)}
    =
    \mathbf{I}
    -\sqrt{\frac{-4bM p}{N}}\,\mathbf{P}
    +\frac{1}{N}
    \left[
        -\mathbf{I}+\frac{\mathbf{P}}{4}
        -\left(\mathbf{I}-\frac{\mathbf{P}}{2}\right)
        (2\mathbf{A}_0+\mathbf{B}_0)\mathbf{P}
    \right]
    +\Ord(N^{-3/2}).
\end{equation}
Here, $\mathbf{P}$ is the spectral projector associated with the nonzero eigenvalue of
$\mathbf{A}_0+\mathbf{B}_0+\mathbf{C}_0$.
Explicitly, 
\begin{equation}
    \mathbf{P}
    = - \frac{\mathbf{A}_0+\mathbf{B}_0+\mathbf{C}_0}
    {4bM p} = \frac12\left(\bI + \frac{\bF_0}{p}\right),
\end{equation}
where the second equality follows from the definition of $\bF_0$.
\end{widetext}

\end{document}